\documentclass[twocolumn]{aastex63}
\usepackage[normalem]{ulem}   
\usepackage{nameref}
\usepackage{hyperref}
\usepackage{amsmath}
\usepackage{amssymb}
\usepackage{mathrsfs}
\usepackage{animate}
\usepackage{graphicx}
\usepackage{rotating}
\usepackage{bbm} 
\usepackage{amsthm}        
\usepackage{comment}

\usepackage{svg}
\usepackage[outline]{contour}

\usepackage{subfigure}
\usepackage{tikz}
\usepackage{mdframed}

\usepackage{lineno}
\usepackage{multirow}

\newcommand{\Tp}{T_\mathrm{p}}

\newcommand{\betav}{\beta_{(v_p^2)}}
\newcommand{\betaTp}{\beta_{(\Tp)}}
\newcommand{\betavper}{\beta_{(v^2_{p \perp})}}

\newcommand{\vvect}{\textbf{v}}
\newcommand{\vvectp}{\textbf{v}_\mathrm{p}}
\newcommand{\vvecte}{\textbf{v}_\mathrm{e}}

\newcommand{\vvectper}{\textbf{v}_\mathrm{\perp}}

\newcommand{\Bvect}{\textbf{B}}

\shorttitle{Existence of Large-Scale Rotating-like Solar Wind Velocity Structures}
\shortauthors{Dakeyo et al.}

\begin{document}

\title{Existence of Large-Scale Rotating-like Velocity Structures in the High-latitude Ulysses Solar Wind Observations}

\correspondingauthor{Jean-Baptiste Dakeyo}
\email{jbdakeyo@berkeley.edu}

\author[0000-0002-1628-0276]{Jean-Baptiste Dakeyo}
\affiliation{Space Sciences Laboratory, University of California, Berkeley, CA, USA}

\author[0000-0002-1989-3596]{Stuart Bale}
\affiliation{Space Sciences Laboratory, University of California, Berkeley, CA, USA}
\affiliation{Department of Physics, University of California, Berkeley, CA, USA}
\affiliation{The Blackett Laboratory, Imperial College London, London, SW7 2AZ, UK}

\begin{abstract}
We investigate the large-scale organization of the solar wind velocity field using Ulysses observations acquired during the 1993--1998 solar-minimum interval. Combining measurements obtained between approximately 1.4 and 5.4 au, we construct latitudinal average profiles of the solar wind bulk velocity in the RTN frame. In addition to recovering the well-known transition from slow low-latitude wind to fast polar wind, we identify organized variations in the tangential and normal velocity components. The resulting orthoradial velocity profile exhibits an approximately antisymmetric organization about the heliographic equator, with rotating-like patterns around $+40^\circ$ and $-50^\circ$. No comparable large-scale organization is apparent in the orthoradial magnetic-field components. We further examine the relative kinetic and magnetic pressure and the alignment between the orthoradial velocity and magnetic fields. These exploratory diagnostics reveal latitude-dependent changes that are spatially associated with the rotating-like patterns, but do not establish their physical origin. Our results highlight a potentially overlooked aspect of large-scale solar wind dynamics and motivate further investigation of its connection to the solar wind source and heliospheric evolution. Due to their wide angular extension observed at Ulysses radial distances, such velocity structures are among the largest spatially extended interplanetary related structures. 
\end{abstract}

\keywords{Solar wind --- Ulysses --- Latitudinal observations --- Plasma dynamics}

\section{Introduction}

The solar wind is a continuously expanding magnetized plasma flowing outward from the solar corona into the heliosphere \citep{parker1958}. Its large-scale properties have been extensively characterized through studies of radial expansion and acceleration \citep{Schwartz1983radial, dakeyo2022, Rivera2024, Berriot2025, dakeyo2026a}, thermodynamic evolution \citep{Halekas2023, Rivera2024, dakeyo2026b}, and magnetic topology \citep{kopp_holzer1976, wang_sheeley1990, dakeyo2024b, Badman2025}. Much of this observational understanding, however, has been developed close to the heliographic ecliptic.

A major advance in characterizing the global solar wind came from the high-latitude observations of Ulysses \citep{Ulysses_mission_ref}. During solar minimum, these observations revealed a bimodal wind: relatively steady fast streams at high latitudes and slower, more variable wind near the heliographic equator \citep{McComas2000, McComas2003}. Previous studies of the high-latitude solar wind have primarily focused on the radial component of the bulk velocity, or wind speed \citep{Phillips1995, McComas2003, Wang2005, Elbert2009}. By comparison, the orthoradial dynamics, described by the tangential and normal velocity components in the RTN frame, have received less attention. These components are generally small relative to the dominant radial expansion and are often discussed in the context of local fluctuations, such as Alfvén waves, or stream interactions.

The unique latitudinal coverage of Ulysses also provides an opportunity to investigate whether the orthoradial velocity exhibits coherent large-scale organization. Such structures could provide information on the global organization of the solar wind and its evolution through the heliosphere. In this Letter, we use Ulysses observations from 1993 to 1998 to characterize the latitudinal profiles of the radial, tangential, and normal bulk velocity components, and to explore their relationship with the magnetic field. In Section~\ref{sec:dataset}, we define the dataset used, then we present the latitudinal profiles in Section~\ref{sec:results}. In Section~\ref{sec:discussion} we interpret the trends observed in Section~\ref{sec:results} and discuss about potential physical implications. We finally summarize the main results and interpretations in Section~\ref{sec:conclusion}.

\begin{figure*}[t]
    \hspace{-0.25cm}
    \includegraphics[width=18.3cm]{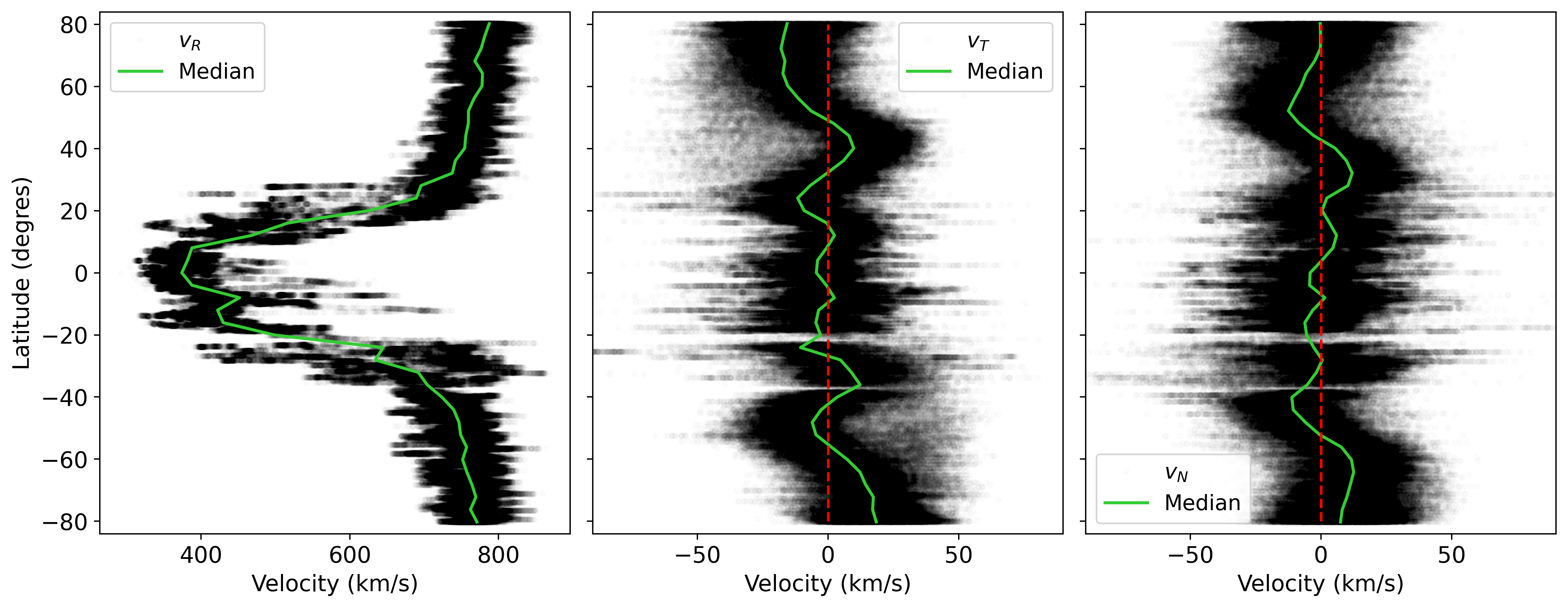}
    \caption{Proton bulk-velocity components observed by Ulysses as a function of heliographic latitude. From left to right: radial, tangential, and normal components. Black points show individual measurements; the green curve shows the mean in each of 40 latitude bins. Red dashed lines indicate zero velocity for the orthoradial components. The average statistical standard error 
    for each variable are $\sigma_{v_R} =\pm0.5$ km/s, $\sigma_{v_T} = \pm0.2$ km/s, and $\sigma_{v_N} =\pm0.2$ km/s.
    }
    \label{fig_v_rtn_theta_all_data_and_mean}
\end{figure*}

\begin{figure*}[t]
    \hspace{-0.25cm}
    \includegraphics[width=18.3cm]{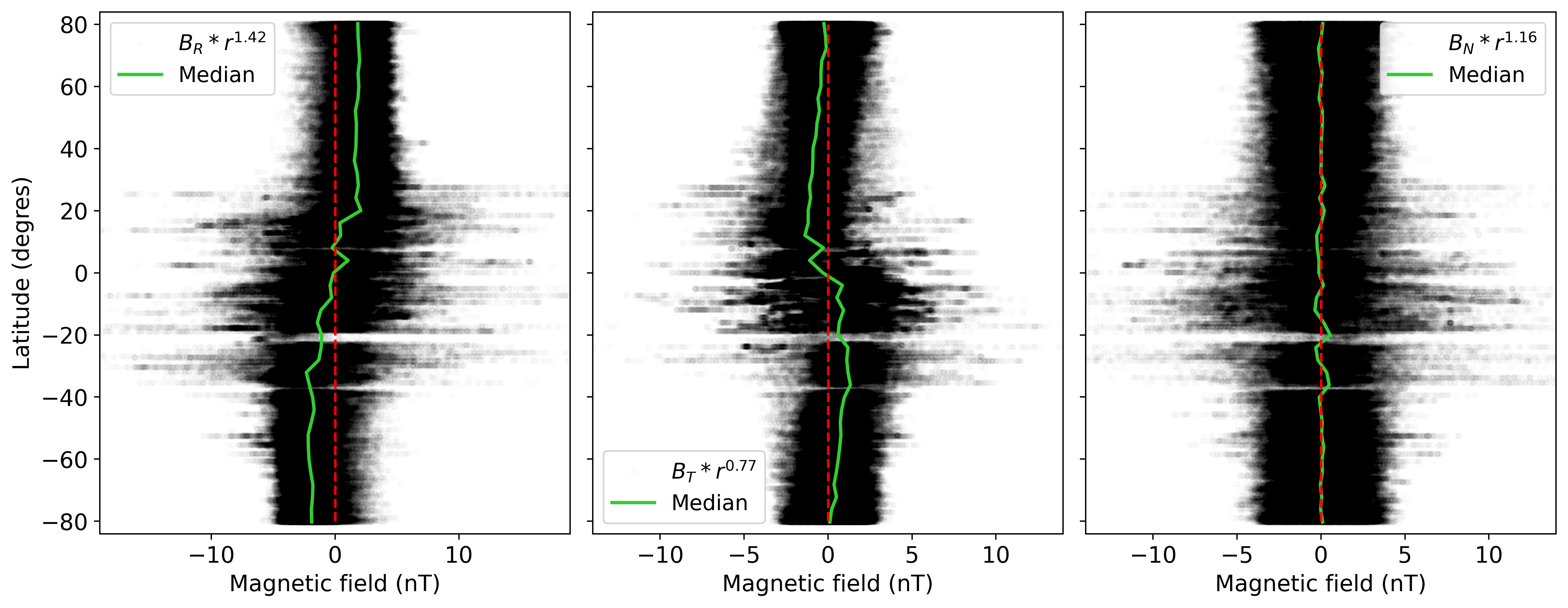}
    \caption{Same as Figure~\ref{fig_v_rtn_theta_all_data_and_mean}, for the magnetic-field components. From left to right: radial, tangential, and normal components. Each component is normalized for its radial evolution to provide equivalent values at 1 au; the power-law exponents used are indicated in the panel legends. The average statistical standard error 
    for each variable are $\sigma_{B_R} =\pm0.03$ nT, $\sigma_{B_T} =\pm0.02$ nT, and $\sigma_{B_N} =\pm0.03$ nT.}
    \label{fig_B_rtn_theta_all_data_and_mean}
\end{figure*}

\section{Dataset and latitudinal profiles}
\label{sec:dataset}

We use re-calibrated Ulysses/SWOOPS proton data acquired between 1993 and 1998, covering the solar-minimum interval between solar cycles 22 and 23 \citep{SWOOP_ref}.\footnote{\href{https://anonftp.cosmos.esa.int/pub/ULYSSES/data/swoops/ions/2018-calibration/}{ULYSSES/data/swoops/ions/2018-calibration/}}. The spacecraft sampled heliographic latitudes from approximately $-80^\circ$ to $+80^\circ$ over heliocentric distances of about 1.4--5.4 au, giving a total of 364,329 measurements. Its trajectory did not, however, provide measurements at every latitude and radial distance since latitude and heliocentric distance are coupled along each polar excursion. This limits the possibility of constructing profiles at fixed radial distance over the full latitude range.

To obtain an overall latitudinal view, we combine measurements across the available radial range. This approach assumes that the large-scale velocity organization has evolved relatively weakly over these distances. The asymptotic radial evolution of the solar wind speed beyond 1 au discussed by \citet{dakeyo2026b} motivates this approximation, although it does not by itself demonstrate that the orthoradial components are equally invariant. We therefore treat the combined profile as an estimate of the large-scale organization over the sampled outer-heliospheric interval, rather than as a simultaneous spatial snapshot. Any residual radial evolution, together with the spacecraft's non-uniform sampling, may broaden or modify the resulting profiles.

For the magnetic field, we account for its radial evolution by scaling the measured components to 1 au using the power-law exponents indicated in Figure~\ref{fig_B_rtn_theta_all_data_and_mean}. This permits a comparison of their latitudinal organization without confusing it with the dominant radial expansion. The scaling may affect the inferred component magnitudes, but the polarity pattern is expected to be preserved over the radial range considered \citep{schatten1969}.

The statistical standard error on the determination of the average values of the latitudinal profiles is defined by \cite[Equation~4]{dakeyo2026b}, and will be indicated in the corresponding plots. 

\section{Results}
\label{sec:results}

We characterize the latitudinal dependence of the measured quantities using 50 latitude bins spanning the $160^\circ$ coverage, corresponding to a bin width of $\sim 3.2^\circ$. Considering all latitudes are mostly scanned equally, it gives approximately $\sim 7300$ measurements per latitudinal bin. For each bin, we calculate the mean of the measurements within it. The individual measurements and mean profiles are shown in Figures~\ref{fig_v_rtn_theta_all_data_and_mean} and \ref{fig_B_rtn_theta_all_data_and_mean}. These profiles emphasize large-scale trends, while retaining the substantial variability present in the observations.

The radial velocity in Figure~\ref{fig_v_rtn_theta_all_data_and_mean} recovers the familiar transition from slow wind at low latitudes to fast wind at high latitudes. The tangential ($v_T$) and normal ($v_N$) components, however, also exhibit organized latitudinal variations. Their mean profiles show an approximately antisymmetric organization about the heliographic equator, with typical amplitudes reaching about $\pm20$ km s$^{-1}$ in $v_T$ and $\pm15$ km s$^{-1}$ in $v_N$. 
While the distributions remain relatively broad, the large-scale trends and the antisymmetric nature are quite apparent. 

The magnetic-field components provide a useful comparison. As expected for this solar-minimum interval, the radial and tangential magnetic fields exhibit opposite dominant polarities in the two hemispheres. However, neither $B_T$ nor $B_N$ displays a mean latitudinal pattern that clearly reproduces the orthoradial-velocity organization. Thus, the observed velocity pattern has no straightforward counterpart in the mean orthoradial magnetic field.

\begin{figure}[t]
    \centering
    \includegraphics[width=8.5cm]{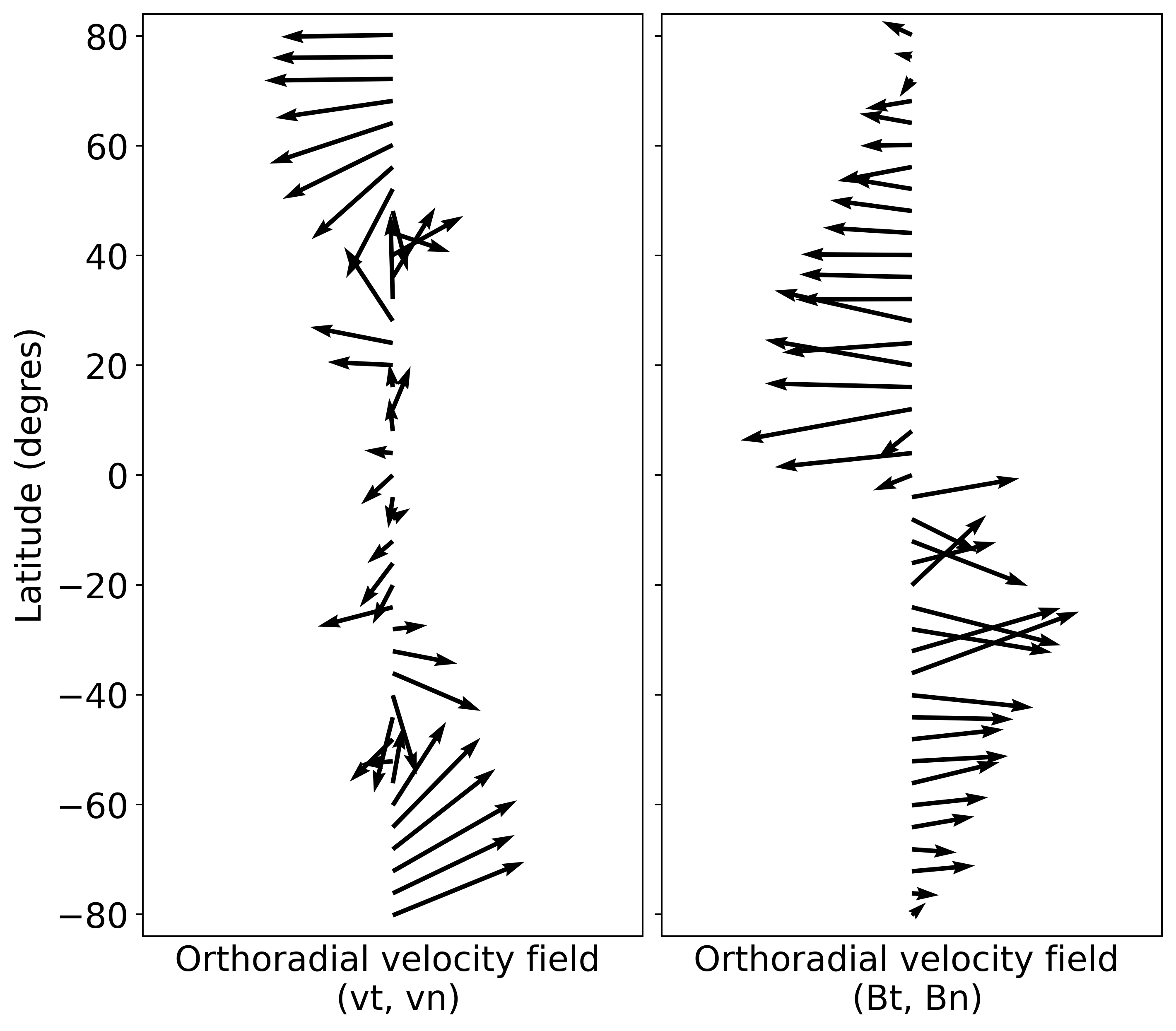}
    \caption{Latitudinal profiles of the mean orthoradial velocity (left) and magnetic-field (right) vectors, constructed from the tangential and normal components in Figures~\ref{fig_v_rtn_theta_all_data_and_mean} and \ref{fig_B_rtn_theta_all_data_and_mean}. The horizontal and vertical directions correspond to the positive tangential and normal directions, respectively.}
    \label{fig_perp_velocity_magnetic_field}
\end{figure}

Figure~\ref{fig_perp_velocity_magnetic_field} presents the mean tangential and normal components as vectors in the orthoradial plane. This representation highlights the nearly antisymmetric organization between the two hemispheres. Near the heliographic equator, the orthoradial flow is comparatively weak and disorganized. At intermediate latitudes, more coherent rotating-like patterns appear around $\theta\approx40^\circ$ in the north and $\theta\approx-50^\circ$ in the south. Each region appears to contain adjacent substructures with opposite changes in vector orientation. We refer to these features as rotating-like patterns because the latitude-dependent vector profiles suggest circulation-like organization. Nevertheless, the available one-dimensional sampling does not, by itself, establish closed vortices or permit a direct determination of the vorticity.

\begin{figure}[t]
    \hspace{-0.2cm}
    \includegraphics[width=8.7cm]{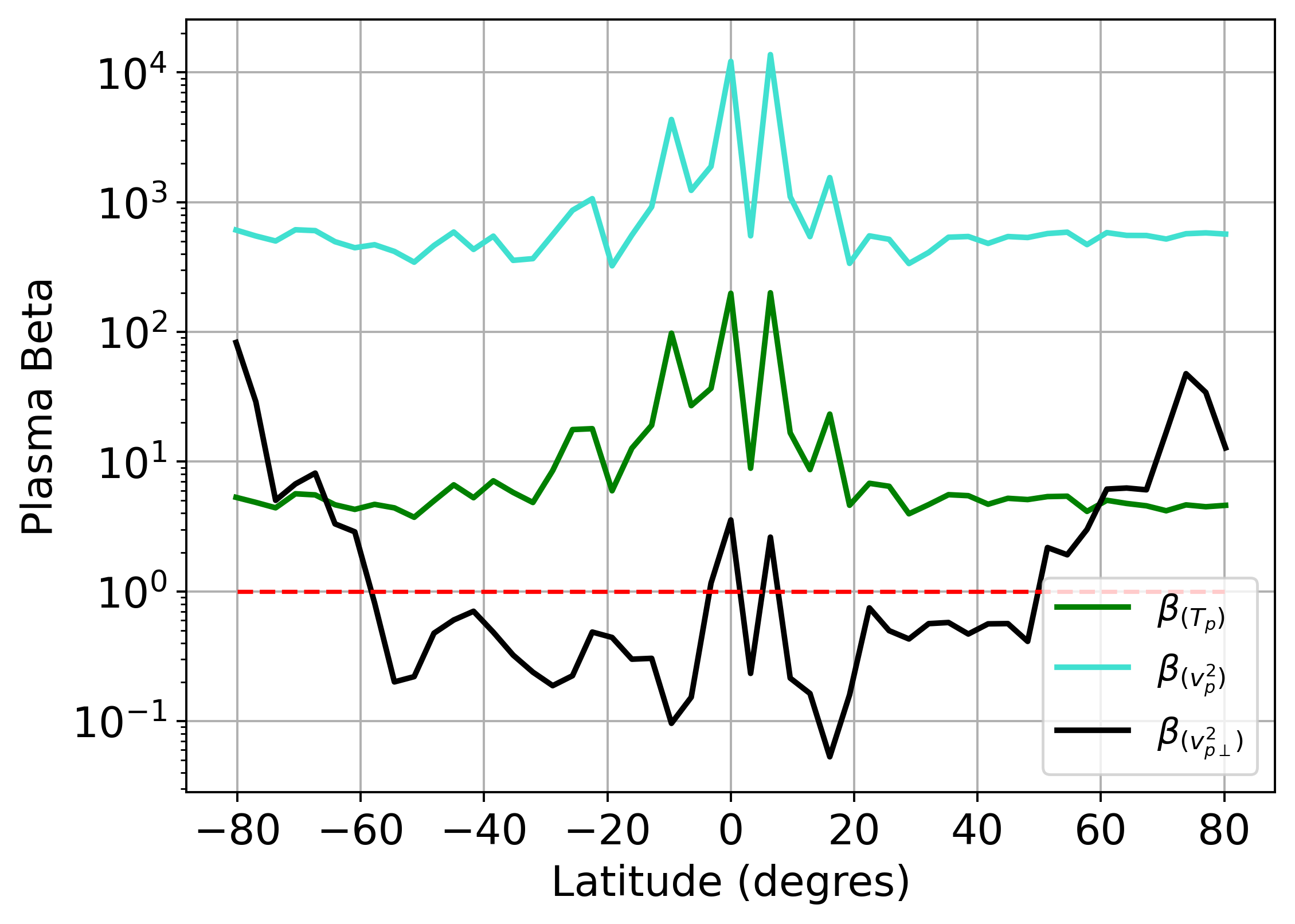}
    \caption{Latitudinal profiles of the proton plasma beta $\betaTp$, the bulk kinetic-to-magnetic energy-density ratio $\betav$, and the orthoradial kinetic-to-magnetic energy-density ratio $\betavper$, as defined in Equations~\eqref{eq:betaTp}--\eqref{eq:beta_vp_perp}. The red dashed line marks unity. The proton temperature and density are treated by the same radial distance normalization as that operated on the magnetic field component, using the 1au normalization factor $\Tp \times r^{1.03} $ and $n \times r^{1.49}$ determined from power law fit on raw data.
    The average statistical standard error
    on the latitudinal profile of $\Tp$ and $n$ are $\sigma_{T_P} =\pm0.001$ MK, $\sigma_{n} =\pm0.02 \:\#.cm^{-3}$ .
    }
    \label{fig_plasma_beta_Tp_vp2}
\end{figure}

To further characterize the relative importance of magnetic and particle pressure (or equivalently energy densities), we consider three dimensionless ratios:
\begin{align}
    \betaTp &= \frac{2\mu_0 n k_B T_p}{B^2}, \label{eq:betaTp} \\
    \betav &= \frac{\mu_0 n m_p v_p^2}{B^2}, \label{eq:beta_vp} \\
    \betavper &= \frac{\mu_0 n m_p v_{p\perp}^2}{B_\perp^2}. \label{eq:beta_vp_perp}
\end{align}
Here, $n$ and $T_p$ are the proton number density and temperature, $v_p$ is the proton bulk speed, and $v_{p\perp}$ and $B_\perp$ are the magnitudes of the orthoradial velocity and magnetic field, respectively.
All quantities are computed using average latitudinal profiles.
The first quantity, $\betaTp$, is the conventional proton plasma beta, i.e., the ratio of proton thermal pressure to magnetic pressure. The second is the ratio of bulk kinetic to magnetic pressure, (considering a kinetic bulk pressure defined as $n m_p v_p^2/2$), which equals to the square of the Alfvén Mach number, $M_A^2$. The third is the corresponding ratio formed from the orthoradial components. We retain the notation used in Figure~\ref{fig_plasma_beta_Tp_vp2}, but distinguish these kinetic-to-magnetic pressure ratios from the conventional plasma beta.

Figure~\ref{fig_plasma_beta_Tp_vp2} shows that $\betaTp$ and $\betav$ exceed unity across the sampled latitudes, indicating that the proton thermal and bulk kinetic energy pressures generally exceed the magnetic pressure. The orthoradial ratio $\betavper$ exhibits a more structured latitudinal dependence. It is substantially greater than unity near the poles ($\theta\lesssim-60^\circ$ and $\theta\gtrsim55^\circ$), whereas values closer to or below unity occur at intermediate and low latitudes. This indicates that the relative magnitudes of the orthoradial kinetic and magnetic energy densities vary with latitude. These ratios characterize the relative pressure, but they do not on their own identify the force responsible for the observed flow.

\section{Discussion}
\label{sec:discussion}

\paragraph{Orthoradial-field alignment and pressure ratios.}
To examine the relative orientation of the velocity and magnetic field, we define the collinearity measures
\begin{align}
    C &= \frac{\vvect . \Bvect}{||\vvect|| \:||\Bvect||} \label{eq:collin_C} \\
    C_\perp &= \frac{\vvectper . \Bvect_\perp}{||\vvectper|| \:||\Bvect_\perp||} \label{eq:collin_C_perp}
\end{align}
computed from the average velocity and magnetic field latitudinal profiles from Figure~\ref{fig_v_rtn_theta_all_data_and_mean} and \ref{fig_B_rtn_theta_all_data_and_mean}.
The first quantity describes the alignment of the full vectors, whereas $C_\perp$ isolates their orthoradial components. Because the solar wind velocity is predominantly radial, $C$ is strongly influenced by the radial magnetic-field component and provides limited information on the orthoradial organization. We therefore focus on $C_\perp$.

\begin{figure}[t]
    \hspace{-0.2cm}
    \includegraphics[width=8.8cm]{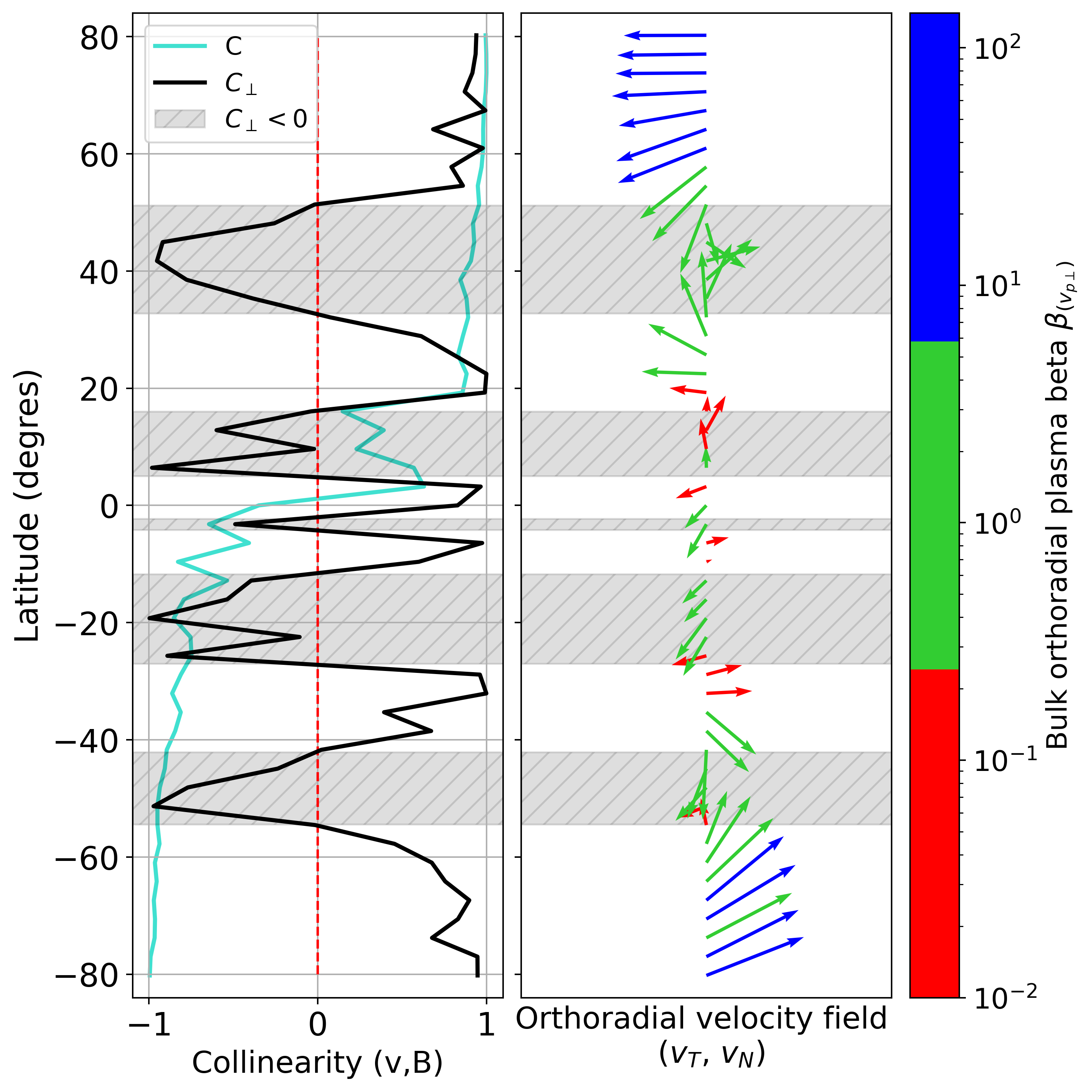}
    \caption{Qualitative comparison of the orthoradial velocity organization with the orthoradial velocity and magnetic field alignment and pressure ratio. Left panel~: latitudinal profiles of $C$ and $C_\perp$ computed from Equations~\eqref{eq:collin_C} and \eqref{eq:collin_C_perp}.  Right panel~: same as left panel of Figure~\ref{fig_perp_velocity_magnetic_field} colored by $\betavper$. Regions of $C_\perp<0$ are indicated by gray hatch area on both panels.}
    \label{fig_perp_velocity_field_collin_beta}
\end{figure}

The left panel of Figure~\ref{fig_perp_velocity_field_collin_beta} shows the latitudinal profiles of $C$ and $C_\perp$. The orthoradial components are generally aligned at high latitudes, for $|\theta|\gtrsim55^\circ$, while their relative orientation varies substantially at lower latitudes and becomes anti-aligned in some bins ($C_\perp<0$). These intervals lie close to the latitudes where the rotating-like velocity patterns are most apparent. The right panel compares the orthoradial velocity vectors with the corresponding value of $\betavper$ and indicates the regions where $C_\perp<0$.

The two mid-latitude patterns, near $-50^\circ$ and $+40^\circ$, occur in regions where $C_\perp<0$ and $\betavper$ is of order unity. Similar combinations appear at some lower latitudes, although the vector organization there is less clearly defined. This spatial correspondence is suggestive, but it does not demonstrate a causal relationship yet. 
These diagnostics show that the relative orthoradial orientation and the ratio of orthoradial kinetic to magnetic pressure vary together across some of the latitudes where the rotating-like patterns occur.

\paragraph{Possible origins.}
A natural possibility is that shear associated with the transition between slow and fast solar wind contributes to the orthoradial organization. However, the strongest radial-velocity gradients occur near the boundaries of the slow-wind belt, around $15^\circ$ and $-25^\circ$, whereas the two clearest rotating-like patterns are located farther into the high-speed wind. This makes a direct explanation in terms of the principal slow--fast transition less compelling, although it does not exclude other sources of shear or subsequent evolution of the flow.

Magnetic forces may also influence the orthoradial motion. The condition $\betavper\lesssim1$ indicates that the orthoradial magnetic pressure is comparable to or greater than the orthoradial bulk kinetic pressure, so magnetic stresses may be dynamically relevant in these regions. However, this ratio is not a measurement of the Lorentz force. Evaluating the latter requires the current density, $\mathbf{J}=en(\vvectp-\vvecte)$, and hence information on the electron as well as proton bulk velocity, together with the magnetic-field geometry. The nearly antisymmetric orthoradial velocities pattern, may qualitatively well match with the Lorentz force magnetic field polarity influence. However, the present observations do not prove that this causes orthoradial velocity patterns.

A further possibility is that the observed organization retains some imprint of large-scale solar photosphere structure. For example, simulations have predicted organized polar and mid-latitude vortical flows in the solar outer interior \citep{Dikpati2024}. Such work motivates considering whether large-scale motions or boundary conditions near the Sun's "surface" could influence the orthoradial organization of the heliosphere, i.e. of the solar wind. The very different plasma regimes and spatial scales prevent a direct identification of the simulated photospheric structures with the patterns observed by Ulysses. More generally, a solar origin imprint could be modified during heliospheric expansion and propagation. The present data do not distinguish this possibility from structures generated or modified within the heliosphere. Hence, questioning about the potential impact of large-scale solar wind sources organization may be coherent. 

\section{Conclusion}
\label{sec:conclusion}

Using Ulysses observations from 1993 to 1998, we have examined the latitudinal organization of the solar wind bulk velocity outside the ecliptic. In addition to recovering the familiar slow equatorial and fast polar wind structure in the radial component, we find organized variations in the tangential and normal components. Their latitudinal average profiles show an approximately antisymmetric organization between the two hemispheres, with two prominent rotating-like structures near $+40^\circ$ and $-50^\circ$. These patterns are not accompanied by a comparable organization in the orthoradial magnetic-field latitudinal average profiles. Due to their wide angular extension when observed at Ulysses radial distances, such rotating-like velocity structures are among the largest spatially extended interplanetary structures observed to date.
Therefore, they may significantly impact the latitudinal dynamics of the solar wind and interplanetary transients.

Our exploratory comparison of orthoradial-field alignment and kinetic-to-magnetic pressure ratios reveals that the two mid-latitude patterns occur near regions where the orthoradial velocity and magnetic field are anti-aligned and their orthoradial pressures are comparable. These associations provide useful constraints for identifying these overlooked rotating-like structures. However, our results only enable us to establish relationships without identifying the specific force or process responsible for the observed organization. Nevertheless, the identification criteria suggest that shear and magnetic stresses may be contributing factors. A possible imprint of large-scale solar wind sources organization is another hypothesis worth investigating. 

The latitudinal profiles combine measurements acquired at different radial distances because of the constraints imposed by the Ulysses trajectory. Although the relatively limited radial interval and the expected asymptotic evolution of the solar wind motivate this approach, residual radial and temporal evolution may affect the detailed profiles. The results should therefore be regarded as an exploratory characterization of the large-scale orthoradial-flow organization over the sampled interval. However, we mostly expect improving the latitudinal statistics for a given radial distance to clarify the observed structures (i.e. precise the rotating-like patterns) rather than obscure them. 
Further mid-latitude observations, such as those that will be obtained by \textit{Solar Orbiter}, could help determine how persistent these patterns are and how they vary with solar conditions.

\acknowledgments{SDB acknowledges support from the Royal
Society Wolfson Visiting Fellowship program.
}

\bibliography{bibliography}{}
\bibliographystyle{aasjournal}


\end{document}